\documentclass[journal=jpclcd,manuscript=letter]{achemso}
\setkeys{acs}{articletitle=true,chaptertitle=true,doi=true,maxauthors=10}
\usepackage[T1]{fontenc}
\usepackage[utf8]{inputenc}
\usepackage{amsmath,amssymb,bm}
\usepackage{textcomp}
\usepackage{graphicx}
\usepackage{booktabs}
\usepackage{placeins}
\usepackage[normalem]{ulem}
\usepackage{float}

\usepackage[hidelinks]{hyperref}
\newcommand{\Tc}{T_{\mathrm C}}
\newcommand{\Tchi}{T_{\chi}^{*}}

\usepackage{xcolor}

\newenvironment{acknowledgments}{\begin{acknowledgement}}{\end{acknowledgement}}


\title{Composition and Size Control of Magnetic Ordering in Ni--Co--Cu Alloys and Nanoparticles}

\author{Zhi-Hao Wang} 
\email{zhihaow@mailbox.sc.edu}
\author{Govinda Kharal} 
\affiliation{SmartState Center for Experimental Nanoscale Physics, Department of Physics and Astronomy, University of South Carolina, Columbia, South Carolina 29208, USA}
\author{Musbau A. Gbadamosi} 
\affiliation{Department of Chemistry, McCausland College of Arts and Sciences, University of South Carolina, Columbia, South Carolina 29208, USA}
\author{John Meynard M. Tengco} 
\affiliation{Department of Chemical Engineering, Molinaroli College of Engineering and Computing, University of South Carolina, Columbia, South Carolina 29208, USA}
\author{Rongying Jin}
\affiliation{SmartState Center for Experimental Nanoscale Physics, Department of Physics and Astronomy, University of South Carolina, Columbia, South Carolina 29208, USA}
\author{Sai Mu}
\email{mus@mailbox.sc.edu}
\affiliation{SmartState Center for Experimental Nanoscale Physics, Department of Physics and Astronomy, University of South Carolina, Columbia, South Carolina 29208, USA}

\begin{tocentry}
\centering
\includegraphics[width=3.25in,height=1.75in]{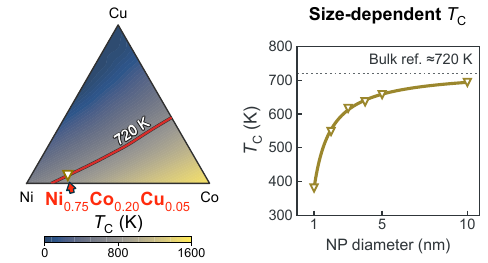}
\end{tocentry}

\begin{document}

\begin{abstract}
Magnetism affects catalysis through spin-dependent surface chemistry and hysteresis heating, the latter favoring a Curie temperature ($\Tc$) slightly above the reaction temperature. Using first-principles calculations, the renormalized random-phase approximation (rRPA), and Monte Carlo simulations, we examine how composition and size control magnetic ordering of random fcc Ni--Co--Cu alloys. Cu reduces the Ni moment by filling Ni minority-spin $d$ states and lowers $\Tc$ mainly by weakening Ni--Ni exchange, whereas Co raises $\Tc$ by adding strongly coupled Co--Co pairs. The rRPA improves agreement with measured bulk $\Tc$ values of Ni, Ni-Co and Ni-Cu alloys, while magnetization measurements on supported alloy nanoparticles provide an experimental verification. Finite size lowers the ordering temperature by up to 16\% at 3~nm. Targeting a bulk $\Tc$ of about 720~K, we identify Ni$_{0.75}$Co$_{0.20}$Cu$_{0.05}$ and predict an ordering temperature above 650~K for particles larger than about 4.5~nm.
\end{abstract}

Magnetism can influence catalysis directly, through spin-dependent surface chemistry, and indirectly, by supplying heat through magnetic hysteresis losses under an alternating field. Enhanced catalytic activity near magnetic transitions~\cite{hedvall1935elektrochem,hedvall1935zpc,hedvall1935sandford,cohn1942influence}, spin-dependent chemisorption~\cite{cao2023spin,garcespineda2019oer,ren2021spinoer,zhou2021spinstate}, and spin-mediated catalyst promotion~\cite{xu2022paramagnetic,xu2024demagnetizing,zhang2024spinpromotion} illustrate the importance of local moments and their ordering. Inductively heated Ni--Co catalysts also demonstrate how magnetic hysteresis losses can be used to drive endothermic reactions~\cite{mortensen2017hysteresis,vinum2018dualfunction,almind2021coniheating}. 
Methylcyclohexane (MCH) dehydrogenation is one such reaction and a promising route to on-demand hydrogen production from a liquid organic hydrogen carrier. Ni-based alloys are being developed as less expensive alternatives to Pt~\cite{alshaikhali2015nonprecious,AlShaikhAli2017Kinetics,koskin2023nisn}, with Cu alloying improving selectivity~\cite{gulyaeva2020nicu,fernandezreixach2025nicu}. To heat this catalyst by magnetic hysteresis, its Curie temperature ($\Tc$) must exceed the reaction temperature ($\sim$ 550-700~K). Above $\Tc$, hysteresis vanishes and heating is suppressed~\cite{almind2021coniheating}. 
Far below $\Tc$, however, the particle moment could be too stable to be fully reversed by typical fields of a few tens of mT at $\sim$100~kHz, so little heat is dissipated~\cite{carrey2011hysteresis}. To utilize hysteresis heating, $\Tc$ should therefore lie slightly above the reaction temperature. 
Cu lowers the Ni moment and $\Tc$, whereas Co increases both the Ni moment and $\Tc$ in Ni-rich alloys~\cite{ahern1958nicu,wohlfarth1949nico,kudrnovsky2008nialloys}, so Co must offset the Cu penalty. Because $\Tc$ also decreases at finite size~\cite{fisher1972finite,binder1981finite,xu2025magneticstatus}, designing magnetically heated Ni-based catalysts requires controlling $\Tc$ through both composition and particle size.

Because Co and Cu shift $\Tc$ in opposite directions, Ni–Co–Cu is a natural system for examining how composition and particle size together control magnetic properties. The separate effects of Co and Cu in Ni-based \emph{binary} alloys are well established~\cite{ahern1958nicu,wohlfarth1949nico,kudrnovsky2008nialloys}, but their balance when both are present requires quantitative calculations on the ternary alloys. 
Alloying changes not only the concentrations of the species but also their local moments, exchange interactions, and thereby $\Tc$. 
Retaining a sizable magnetization is also required for effective inductive heating. 
Here we combine density functional theory (DFT) calculations and thermodynamic simulations to connect alloy composition to magnetization and magnetic ordering in \emph{random} face-centered cubic (\emph{fcc}) alloys and nanoparticles. 
Using coherent-potential approximation (CPA)~\cite{soven1967cpa,stocks1978kkr} as implemented in SPR-KKR code~\cite{ebert2011kkr}, we calculate the magnetic properties across the ternary composition space and disentangle the concentration and exchange contributions to $\Tc$ at the mean-field level. 
A fixed-moment Heisenberg model is known to underestimate $\Tc$ of Ni and Ni-rich alloys~\cite{pajda2001exchange,kudrnovsky2008nialloys}. To correct for this, we compute bulk $\Tc$ with Bruno's renormalized random-phase approximation (rRPA)~\cite{bruno2003renormalized} and use it to rescale the Monte Carlo ordering temperature of 1--10 nm nanoparticles. Magnetization measurements on SiO$_2$-supported Ni--Co and Ni--Co--Cu nanoparticles provide a experimental reference. On this basis, we identify Ni--Co--Cu compositions with a bulk $\Tc$ of slightly above 700~K and determine the size dependence of the ordering temperature for one of them, Ni$_{0.75}$Co$_{0.20}$Cu$_{0.05}$ ($T^\text{bulk}_{\mathrm C}$= 720~K). 

\begin{figure*}[!htbp]
  \centering
  \includegraphics[width=0.98\textwidth]{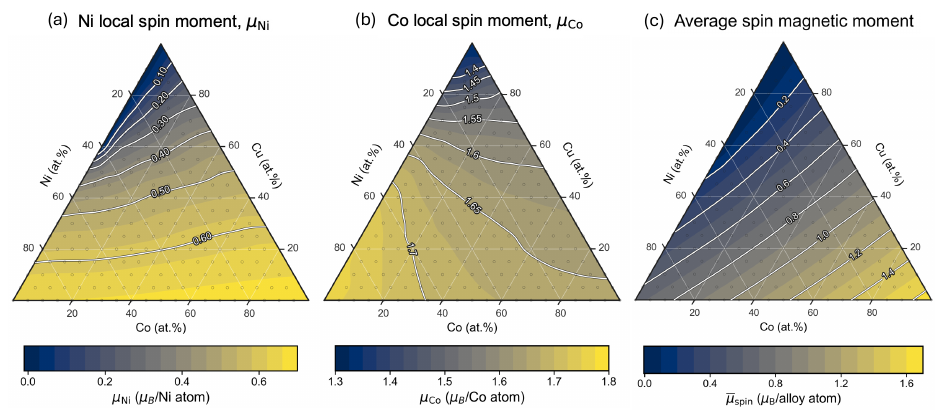}
  \caption{Composition dependence of spin magnetic moments in random fcc Ni--Co--Cu alloys. (a) Ni local spin moment per Ni atom, $\mu_{\mathrm{Ni}}$. (b) Co local spin moment per Co atom, $\mu_{\mathrm{Co}}$. (c) Average spin magnetic moment per alloy atom, $\bar{\mu}_{\mathrm{spin}}$.}
  \label{fig:bulk}
\end{figure*}

We first establish how Co and Cu substitutions change the local moments of Ni-based bulk alloys. At each composition, the equilibrium fcc lattice parameter $a$ is obtained by fitting the total energy as a function of $a$ and is used for subsequent calculations. Details are provided in Figure~S1 and Section~S1 of the Supporting Information (SI). Figure~\ref{fig:bulk} shows the Ni and Co local moments and the averaged magnetization per atom across the ternary composition space. 
The two substituents act on the local moments in opposite ways. Along the Cu-free Ni--Co edge, the Ni moment increases only slightly with Co concentration, while the Co moment decreases slightly, from 1.75 (5\% Co) to $1.66\,\mu_{\mathrm B}$ (95\%~Co), but remains substantially larger than the Ni moment throughout. Replacing Ni with Co therefore raises the total moment. Along the Co-free Ni--Cu edge, by contrast, increasing the Cu fraction from 0 to 50~at.\% reduces the Ni moment from $0.66\,\mu_{\mathrm B}$ (elemental Ni) to $0.33\,\mu_{\mathrm B}$.
Because the Cu $3d$ band lies well below the Fermi level and remains nearly full~\cite{stocks1978kkr}, the extra valence electron from each substitutional Cu atom mainly occupies Ni minority-spin $d$ states and fills the minority holes that set the Ni moment~\cite{ahern1958nicu,kudrnovsky2008nialloys}. Consistent with the Slater--Pauling picture~\cite{slater1937nickel,pauling1938metals}, the calculated moment per alloy atom at 50~at.\%~Cu ($0.33/2\approx0.17\,\mu_{\mathrm B}$) is close to the value of $0.66-0.5\approx0.16\,\mu_{\mathrm B}$ expected if each Cu atom adds one electron in spin-minority channel. 
 Cu therefore lowers the magnetization not only by diluting Ni but also by reducing the moment on the remaining Ni atoms. As Cu increases further, the Ni moment collapses in the Cu-rich, Co-poor corner, whereas the Co moment remains much less sensitive to composition. These trends hold across the ternary and together determine the average magnetization in Figure~\ref{fig:bulk}(c).  

\begin{figure*}[!htbp]
  \centering
  \includegraphics[width=0.98\textwidth]{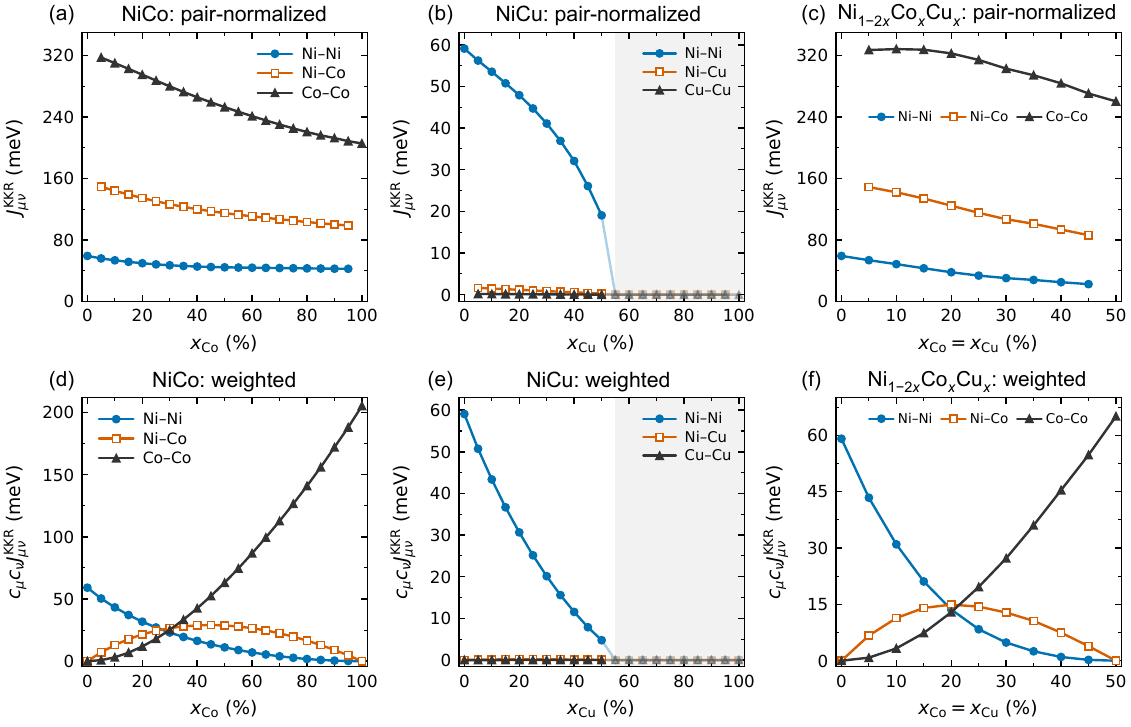}
  \caption{Composition-resolved ferromagnetic exchange in random fcc NiCo, NiCu, and Ni$_{1-2x}$Co$_x$Cu$_x$. (a--c) Pair-normalized exchange sums $J_{\mu\nu}^{\mathrm{KKR}}$. (d--f) Concentration-weighted exchange terms $c_\mu c_\nu J_{\mu\nu}^{\mathrm{KKR}}$, with $c_\mu$ the atomic fraction of species $\mu$. Shading in (b) and (e) marks Cu-rich compositions ($\geq$55\% Cu) in which the self-consistent Ni moment vanishes.}
  \label{fig:exchange_composition}
\end{figure*}

To describe spin interactions in Ni-Co-Cu alloys, we use the classical Heisenberg Hamiltonian $\mathcal H_{\mathrm{ex}}=-\sum_{i<j}\mathcal J_{ij}^{\mu_i\mu_j}\bm e_i\cdot\bm e_j$, where $\mu_i$ denotes the species occupying site $i$ and $\bm e_i$ its spin unit vector. The exchange parameters $J_{ij}^{\mu_i\mu_j}$ are obtained using the magnetic force theorem~\cite{liechtenstein1987exchange} within the CPA effective medium (see Section~S1 of the SI for definition).
Using Ni$_{0.75}$Co$_{0.15}$Cu$_{0.10}$ as a representative alloy, we show the calculated species-pair-resolved exchange interactions as a function of interatomic distance in Figure~S4 of the SI.
For classical spins represented by unit vectors, each exchange parameter absorbs the magnitudes of the two local moments and the intrinsic exchange coupling between them. Figure~\ref{fig:exchange_composition} separates two quantities that chemical substitution changes simultaneously. The pair-normalized exchange sum $J_{\mu\nu}^{\mathrm{KKR}}=\sum_{\bm R}J_{0\bm R}^{\mu\nu,\mathrm{KKR}}$, evaluated within $R\leq5a$, measures the summed coupling of a reference atom (species $\mu)$ to all the neighbors of a specified species $\nu$. The concentration-weighted sum $c_\mu c_\nu J_{\mu\nu}^{\mathrm{KKR}}$ additionally accounts for how often that pair occurs in the random alloy. 
At the mean field level, $\Tc$ is proportional to the largest eigenvalue of the concentration-weighted exchange matrix $A_{\mu\nu}=c_\nu J_{\mu\nu}^{\mathrm{KKR}}$, which contains both the exchange and the concentrations. (See Section~S1 in the SI for discussion).  

In NiCo, the pair-normalized Co--Co and Ni--Co sums decrease with increasing Co concentration (Figure~\ref{fig:exchange_composition}a). Yet the weighted Co--Co term increases (Figure~\ref{fig:exchange_composition}d), because the growing number of Co--Co pairs outweighs the weakening of the exchange strength. The weighted Ni--Co term peaks at 45\% Co. Across the entire NiCo composition, the Co--Co and Ni--Co sums remain about 5--6 and 2--3 times larger than Ni--Ni, respectively. This enhancement largely reflects the larger Co moment: normalizing each sum by the product of the corresponding local moments gives a Ni--Co coupling comparable to Ni--Ni, and a Co--Co coupling of a similar order.
In NiCu, the pair-normalized Ni--Ni exchange weakens with Cu addition, consistent with the reduction of the Ni moment (Figure~\ref{fig:exchange_composition}b). The decreasing Ni concentration further suppresses the weighted Ni--Ni term (Figure~\ref{fig:exchange_composition}e), while all Cu-containing terms are negligible due to the diminishing Cu local moment. Cu therefore acts as a nearly nonmagnetic diluent that also weakens the coupling between the remaining Ni atoms.
The Ni--Co--Cu ternary alloys combine both effects.
Along the Ni$_{1-2x}$Co$_x$Cu$_x$ line, the weighted Ni--Co term peaks at intermediate composition ($x=20\%$), whereas the weighted Co--Co term dominates toward the Ni-poor end (Figure~\ref{fig:exchange_composition}c,f; full ternary maps in Figure~S5), even though the Co--Co interaction slightly decreases with Co/Cu alloying. 

With the exchange parameters in hand, the multicomponent mean field approximation (MFA), relying only on exchange sums and concentration, gives a quick estimate of $\Tc$ across the full composition in the ternary alloys (see Section~S1 in the SI for method, and Figure~S3 for ternary $T^\text{MFA}_{\mathrm C}$ map). The ternary $T^\text{MFA}_{\mathrm C}$ map agrees with the previous interpretation of the weighted exchange sums. It reproduces the measured composition trends of bulk NiCo and NiCu (Figure~S2e, f)~\cite{wohlfarth1949nico,ahern1958nicu}, but not their absolute values, particularly for Ni (457~K from MFA versus 631~K from the measurement~\cite{yu2008nickel}). This underestimate is a known limitation of the fixed-moment Heisenberg model for itinerant Ni~\cite{pajda2001exchange,yu2008nickel,ruban2007}. For \emph{fcc}-Co, the MFA value ($T^\text{MFA}_{\mathrm C} = 1589~$K) exceeds the measured 1388~K~\cite{colvin1965fccco} by 14\%, as expected when spin correlations are neglected.

Separating concentration and exchange contributions within the MFA (Figure~S6 and Section~S2 in the SI) shows that Co and Cu act differently. In NiCo, Co raises $\Tc$ mainly by adding more strongly coupled Co--Co pairs (consistent with Ref.~\cite{kudrnovsky2008nialloys}), whereas the weakening of the exchange offsets about one-third of the increase. In NiCu, however, the weakening of Ni--Ni exchange and the dilution of Ni--Ni pairs contribute comparably to the reduction in $\Tc$. The same pattern holds along Ni$_{1-2x}$Co$_x$Cu$_x$ alloys.  

\begin{figure*}[!htbp]
\centering
\includegraphics[width=0.98\textwidth]{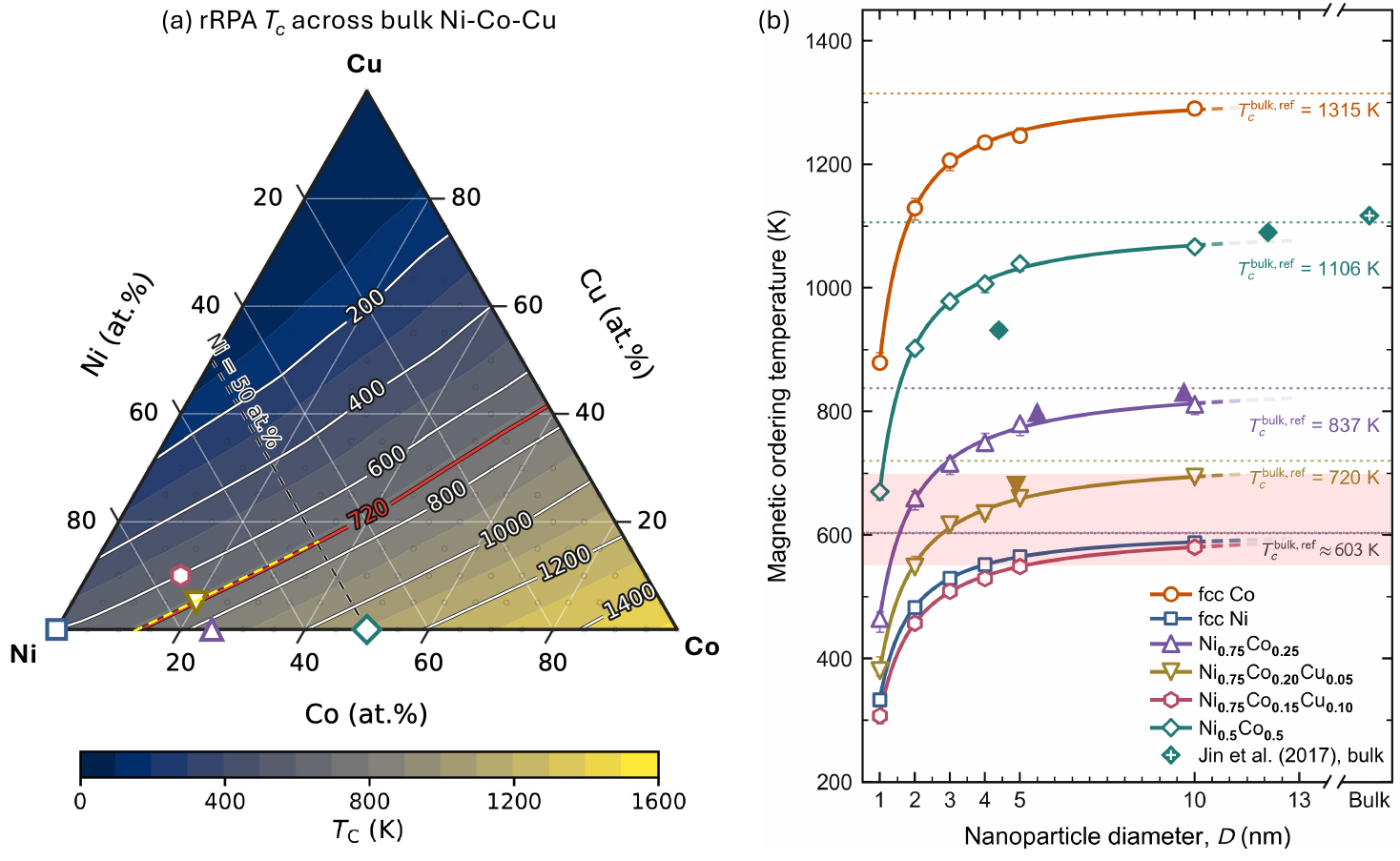}
\caption{Composition and size dependence of magnetic ordering. (a) Bulk rRPA Curie-temperature map of random fcc Ni--Co--Cu alloys. The red contour marks 720~K and the yellow dashed line its linear approximation in the Ni-rich region. (b) Rescaled Monte Carlo susceptibility-peak temperatures (open symbols; only fcc Co is unscaled)
Solid curves are finite-size fits and dashed curves their extrapolations. Horizontal dotted lines indicate bulk reference temperatures, and the shaded region marks the approximate reaction-temperature range (550--700~K). 
Filled symbols at finite sizes show characteristic temperatures obtained from power-law fits to magnetization measurements of SiO$_2$-supported nanoparticles, plotted at their XRD-derived crystallite sizes (see Section~S6 of the SI for details).
The crossed diamond denotes the bulk $\Tc=1117$~K of Ni$_{0.5}$Co$_{0.5}$~\cite{jin2017thermophysical}.
}
  \label{fig:finite}
\end{figure*}

For a quantitative comparison with experiment, we recompute bulk $\Tc$ from the same exchange parameters with the rRPA following Bruno \emph{et al.}~\cite{bruno2003renormalized}, which corrects the underestimated $\Tc$ of Ni and Ni-rich alloys~\cite{kudrnovsky2008nialloys}.
 
The bare RPA $\Tc$ is obtained from a Brillouin-zone summation using the Fourier transform of the calculated exchange parameters $J_{ij}$, followed by Bruno's correction based on the moments and exchange splittings (Section~S3 in SI). 

\begin{table}[tbp]
\centering
\caption{Comparison of calculated rRPA $\Tc$ with experimental values for selected \emph{bulk} Ni, Ni--Co, and Ni--Cu compositions.}
\label{tab:rrpa_tc_comparison}
\small
\renewcommand{\arraystretch}{1.15}
\setlength{\tabcolsep}{5pt}
\begin{tabular}{lcc}
\toprule
Composition (at.\%) & \shortstack{rRPA\\$\Tc$ (K)} & \shortstack{Experiment\\$\Tc$ (K)} \\
\midrule
fcc Ni & 603 & 631~\cite{legendre2011nickel} \\
$\mathrm{Ni}_{75}\mathrm{Co}_{25}$ & 837 & 900~\cite{leger1971curie} \\
$\mathrm{Ni}_{50}\mathrm{Co}_{50}$ & 1106 & 1117~\cite{jin2017thermophysical} \\
$\mathrm{Ni}_{25}\mathrm{Co}_{75}$ & 1331 & 1253~\cite{broniewski1935nico} \\
$\mathrm{Ni}_{50}\mathrm{Cu}_{50}$ & 54 & 58~\cite{takahashi1996nicu} \\
\bottomrule
\end{tabular}
\end{table}

The rRPA Curie-temperature map (Figure~\ref{fig:finite}a) follows the composition trends obtained from MFA but substantially improves the absolute temperatures. For the selected bulk compositions in Table~\ref{tab:rrpa_tc_comparison}, the calculated temperatures differ from the experimental values by approximately 1--7\%.
Co raises $\Tc$ from about 600~K for Ni to 735~K for Ni$_{0.85}$Co$_{0.15}$, and subsequent substitution of Ni by Cu, yielding Ni$_{0.75}$Co$_{0.15}$Cu$_{0.10}$, returns to the $\Tc$ of Ni [see red hexagon in Fig~\ref{fig:finite}(a)]. 
To identify alloy compositions with a bulk ordering temperature slightly above the approximate 550--700~K reaction-temperature range, we highlight the 720~K rRPA contour (red solid line) in Figure~\ref{fig:finite}(a). Within the Ni-rich region ($1-x-y\geq0.50$), this contour is well approximated by $y\simeq0.1362+1.279x$ (yellow dashed line) for $0\leq x\lesssim0.16$, where $x$ and $y$ are the Cu and Co atomic fractions, respectively. Thus, each additional 10~at.\% Cu requires approximately 13~at.\% Co to maintain a bulk ordering temperature of 720~K.

Because magnetic catalysts are typically nanoparticles, we next examine how particle size affects the ordering temperature of the six fcc compositions in Figure~\ref{fig:finite}(b), including elemental Ni and Co. For each composition, we construct isolated truncated-octahedral particles with diameters $D=1$, 2, 3, 4, 5, and 10~nm, defined by the separation between opposite $\{100\}$ facets. The particles retain the bulk exchange parameters, with bonds beyond the free surface removed.
Thermodynamic simulations are performed using Monte Carlo method, as implemented in VAMPIRE code~\cite{vampiremanual2018}. Ordering is characterized by $\Tchi$, the temperature at which the Monte Carlo susceptibility $\chi_{|m|}$ reaches its maximum. For a finite particle, this peak marks a size-dependent crossover rather than a thermodynamic critical point. Because Monte Carlo also underestimates the bulk $\Tc$ of Ni-rich alloys, we rescale relevant ordering temperatures of each composition by the ratio of its bulk rRPA $\Tc$ ($T_{{\mathrm C}, \text{bulk}}^{\mathrm{rRPA}} $) and Monte Carlo predicted value ($T_{\chi,\mathrm{bulk}}^{\mathrm{MC}}$) for bulk~\cite{bruno2003renormalized,kudrnovsky2008nialloys}:

\begin{equation}
T_{\chi,\mathrm{cal}}^{*}(D)=g\,T_{\chi}^{*}(D),\qquad
g=\frac{T_{{\mathrm C}, \text{bulk}}^{\mathrm{rRPA}}}{T_{\chi,\mathrm{bulk}}^{\mathrm{MC}}},
\label{eq:bulk_scale}
\end{equation}
For fcc Co, whose Monte Carlo bulk ordering temperature differs from the experimental value by about 5\%, no rescaling is applied~\cite{kudrnovsky2008nialloys}. This post-processing adjusts the MC temperature scale without directly solving finite-particle rRPA. 
The bare RPA, rRPA, and periodic Monte Carlo ordering temperatures are summarized in Table~S1 of the SI. The correction procedure and the differences between the RPA and Monte Carlo models are described in Sections~S3 and S4 of the SI.

Then, the size dependence of the ordering temperature [$T(D)$] is well described by
\begin{equation}
T(D)=T_{\infty}^{\mathrm{fit}}\left[1-\left(\frac{D_0}{D}\right)^p\right],
\label{eq:finite_size_fit}
\end{equation}
where $T_{\infty}^{\mathrm{fit}}$ is the large-size limit (approximately, bulk value) and $D_0$ and $p$ are fitting parameters, included in the SI for each composition studied here.  

Figure~\ref{fig:finite}(b) shows that $\Tchi$ decreases monotonically with decreasing particle size for all compositions. At 10~nm, $\Tchi$ reaches 96--98\% of the bulk value, but at 1~nm it falls to 51--67\%. The suppression is stronger in the Ni-rich alloys: at 3~nm, $\Tchi$ lies 12--16\% below the bulk value for Ni, Ni$_{0.75}$Co$_{0.25}$, and Ni$_{0.75}$Co$_{0.15}$Cu$_{0.10}$, compared with about 9\% for fcc Co. The fitted exponents are close to unity ($p\approx1.0$--1.2; Table~S2 of the SI), consistent with the increasing fraction of missing exchange bonds at the particle surfaces and the approximate $1/D$ scaling of the surface-to-volume ratio.   
Relative to a representative reaction temperature of 650~K, the compositions fall into three groups. For Ni and Ni$_{0.75}$Co$_{0.15}$Cu$_{0.10}$, both the bulk $\Tc$ ($\approx603$~K) and $\Tchi$ at every size lie below it, so these particles would be paramagnetic at 650~K. Ni$_{0.75}$Co$_{0.25}$ remains above 650~K for $D\geq2$~nm, and Ni$_{0.5}$Co$_{0.5}$ and Co remain above it even at 1~nm.  

Experimental measurements provide a reference for the calculated ordering temperatures of nanoparticles. The SiO$_2$-supported nanoparticle samples were prepared by incipient wetness impregnation, and temperature-dependent magnetization was measured during heating under a constant field of 5~T using a vibrating sample magnetometer (VSM) in a DynaCool system (Quantum Design). Crystallite sizes were estimated from X-ray diffraction (XRD) using the Scherrer equation. Experimental procedures, diffraction patterns, and magnetization fitting details are provided in Section~S6 of the SI.
The filled symbols in Figure~\ref{fig:finite}(b) represent magnetic characteristic temperatures $T_{\mathrm C}^{\mathrm{fit}}$ obtained from power-law fits to the measured $M(T)$ curves using a common empirical exponent for all five samples (Section~S6.3 of the SI). For Ni$_{0.75}$Co$_{0.25}$, the fitted temperature increases from 799 to 832~K as the XRD coherent-domain size increases from 5.5 to 9.7~nm. For Ni$_{0.5}$Co$_{0.5}$, the corresponding temperatures are 931 and 1090~K at 4.4 and 12.1~nm, respectively.

As noted earlier, efficient inductive heating favors ordering temperatures just above the reaction temperature, where reduced magnetization and anisotropy bring the switching field within typical alternating-field limits~\cite{carrey2011hysteresis,almind2021coniheating}.
Guided by the rRPA map, we select Ni$_{0.75}$Co$_{0.20}$Cu$_{0.05}$, with a bulk $\Tc$ of 720~K (Figure~\ref{fig:finite}a). For nanoparticles of this composition, the calculated ordering temperature remains above 650~K for $D\gtrsim4.5$~nm (Figure~\ref{fig:finite}b), making this alloy a candidate for inductive heating in this size range while retaining the Cu content introduced for selectivity. To validate our prediction, a SiO$_2$-supported sample of this nominal composition was synthesized. The sample yields an XRD coherent-domain size of approximately 4.9~nm and a fitted magnetic characteristic temperature of 679~K, in reasonable agreement with the calculated ordering temperature of approximately 657~K at this size.

Our models assume random solid solutions with bulk-derived magnetic parameters, neglecting surface segregation, surface-modified magnetism, and support effects. The rRPA rescaling further assumes that Monte Carlo captures the fractional finite-size reduction in ordering temperature. The similar size dependence obtained with different exchange cutoffs for Ni$_{0.75}$Co$_{0.25}$ is consistent with this assumption (Figure~S7 of the SI). These calculations thus provide a baseline for understanding geometric finite-size effects.

In summary, alloy composition governs local moments and exchange interactions, while composition and particle size jointly control magnetic ordering in Ni--Co--Cu alloys. The concentration--exchange decomposition reveals that Co raises the ordering temperature primarily by increasing the number of strongly coupled Co--Co pairs, whereas Cu lowers it through magnetic dilution and weakened Ni--Ni exchange. The rRPA-calculated bulk $\Tc$ values enable a quantitative comparison with experimental measurements and reveal a Co--Cu compensation relation in Ni--Co--Cu. 
Combining these calculations with Monte Carlo simulations captures the finite-size reduction in the ordering temperature, which is experimentally validated by our magnetization measurements on selected synthesized nanoparticles, Ni$_{0.5}$Co$_{0.5}$, Ni$_{0.75}$Co$_{0.25}$, Ni$_{0.75}$Co$_{0.20}$Cu$_{0.05}$. 
Targeting bulk $\Tc$ of 720~K, we identify a series of alloy compositions using the compensating effects of Co and Cu, from which we select 
Ni$_{0.75}$Co$_{0.20}$Cu$_{0.05}$, whose predicted magnetic ordering temperature remains above 650~K for particle diameters exceeding approximately 4.5~nm. 
These results provide a basis for the composition and size design of magnetic catalyst nanoparticle alloys suitable for hysteresis heating. 

\FloatBarrier

\begin{acknowledgments}
 This material is based upon work supported by the U.S. Department of Energy, Office of Science, Office of Basic Energy Sciences under Award Number DE-SC0026131. 
The research used resources of the National Energy Research Scientific Computing Center, a DOE Office of Science User Facility supported by the Office of Science of the U.S. Department of Energy under Contract No. DE-AC02-05CH11231 using NERSC Award No. BES-ERCAP0037497.
We also used the Expanse supercomputer at the San Diego Supercomputer Center through allocations PHY230093 from the Advanced Cyberinfrastructure Coordination Ecosystem: Services \& Support (ACCESS) program, which is supported by National Science Foundation Grants No.2138259, No. 2138286, No. 2138307, No. 2137603, and No. 2138296.

\end{acknowledgments}

\begin{suppinfo}
Composition-dependent fcc lattice parameters and computational methods; exchange conventions; mean-field magnetization and Curie-temperature results; distance- and composition-dependent exchange interactions; concentration--exchange decomposition; bulk RPA/rRPA calculations and Co--Cu compensation; Monte Carlo temperature calibration and finite-size fits; numerical convergence and sensitivity checks; experimental sample synthesis, X-ray diffraction patterns and crystallite-size analysis, temperature-dependent magnetization measurements, and power-law fitting parameters (PDF).
\end{suppinfo}

\bibliography{references}

@article{hedvall1935elektrochem,
  author  = {Hedvall, J. A.},
  journal = {Zeitschrift f{\"u}r Elektrochemie},
  year    = {1935}, volume = {41}, pages = {445}
}

@article{hedvall1935zpc,
  author  = {Hedvall, J. A. and Hedin, R. and Persson, O.},
  journal = {Zeitschrift f{\"u}r Physikalische Chemie B},
  year    = {1935}, volume = {27}, pages = {196}
}

@article{hedvall1935sandford,
  author  = {Hedvall, J. A. and Sandford, F.},
  journal = {Zeitschrift f{\"u}r Physikalische Chemie B},
  year    = {1935}, volume = {29}, pages = {455}
}

@article{ren2021spinoer,
  author  = {Ren, X. and Wu, T. and Sun, Y. and Li, Y. and Xian, G. and Liu, X. and Shen, C. and Gracia, J. and Gao, H.-J. and Yang, H. and Xu, Z. J.},
  title   = {Spin-Polarized Oxygen Evolution Reaction under Magnetic Field},
  journal = {Nature Communications}, year = {2021}, volume = {12}, pages = {2608},
  doi     = {10.1038/s41467-021-22865-y}
}

@article{zhou2021spinstate,
  author  = {Zhou, G. and Wang, P. and Li, H. and Hu, B. and Sun, Y. and Huang, R. and Liu, L.},
  title   = {Spin-State Reconfiguration Induced by Alternating Magnetic Field for Efficient Oxygen Evolution Reaction},
  journal = {Nature Communications}, year = {2021}, volume = {12}, pages = {4827},
  doi     = {10.1038/s41467-021-25095-4}
}

@article{garcespineda2019oer,
  author  = {Garc{\'e}s-Pineda, F. A. and Blasco-Ahicart, M. and Nieto-Castro, D. and L{\'o}pez, N. and Gal{\'a}n-Mascar{\'o}s, J. R.},
  title   = {Direct Magnetic Enhancement of Electrocatalytic Water Oxidation in Alkaline Media},
  journal = {Nature Energy}, year = {2019}, volume = {4}, pages = {519--525},
  doi     = {10.1038/s41560-019-0404-4}
}

@article{slater1937nickel,
  author  = {Slater, J. C.},
  title   = {Electronic Structure of Alloys},
  journal = {Journal of Applied Physics},
  year    = {1937},
  volume  = {8},
  pages   = {385--390},
  doi     = {10.1063/1.1710311}
}

@article{cohn1942influence,
author    = {Cohn, Gunther and Hedvall, J. Arvid},
title     = {The Influence of the Transition from Ferromagnetism to Paramagnetism on Catalytic Activity},
journal   = {The Journal of Physical Chemistry},
volume    = {46},
number    = {8},
pages     = {841--847},
year      = {1942},
publisher = {ACS Publications},
doi       = {10.1021/j150422a006}
}

@article{ruban2007,
  title = {Temperature-induced longitudinal spin fluctuations in Fe and Ni},
  author = {Ruban, A. V. and Khmelevskyi, S. and Mohn, P. and Johansson, B.},
  journal = {Phys. Rev. B},
  volume = {75},
  issue = {5},
  pages = {054402},
  numpages = {7},
  year = {2007},
  month = {Feb},
  publisher = {American Physical Society},
  doi = {10.1103/PhysRevB.75.054402},
  url = {https://link.aps.org/doi/10.1103/PhysRevB.75.054402}
}

@article{pauling1938metals,
  author  = {Pauling, Linus},
  title   = {The Nature of the Interatomic Forces in Metals},
  journal = {Physical Review},
  year    = {1938},
  volume  = {54},
  pages   = {899--904},
  doi     = {10.1103/PhysRev.54.899}
}

@article{AlShaikhAli2017Kinetics,
  author  = {Al-ShaikhAli, A. H. and Jedidi, A. and Anjum, D. H. and Cavallo, L. and Takanabe, K.},
  title   = {Kinetics on {NiZn} bimetallic catalysts for hydrogen evolution via selective dehydrogenation of methylcyclohexane to toluene},
  journal = {ACS Catalysis},
  year    = {2017},
  volume  = {7},
  number  = {3},
  pages   = {1592--1600},
  doi     = {10.1021/acscatal.6b03299},
  url     = {https://doi.org/10.1021/acscatal.6b03299}
}

@article{ebert2011kkr,
  author  = {Ebert, H. and K{\"o}dderitzsch, D. and Min{\'a}r, J.},
  title   = {Calculating Condensed Matter Properties Using the {KKR} Green's Function Method---Recent Developments and Applications},
  journal = {Reports on Progress in Physics},
  volume  = {74},
  number  = {9},
  pages   = {096501},
  year    = {2011},
  doi     = {10.1088/0034-4885/74/9/096501}
}

@article{soven1967cpa,
  author  = {Soven, P.},
  title   = {Coherent-Potential Model of Substitutional Disordered Alloys},
  journal = {Physical Review},
  volume  = {156},
  number  = {3},
  pages   = {809--813},
  year    = {1967},
  doi     = {10.1103/PhysRev.156.809}
}

@article{stocks1978kkr,
  author  = {Stocks, G. M. and Temmerman, W. M. and Gy{\"o}rffy, B. L.},
  title   = {Complete Solution of the {Korringa--Kohn--Rostoker} Coherent-Potential-Approximation Equations: {Cu--Ni} Alloys},
  journal = {Physical Review Letters},
  volume  = {41},
  number  = {5},
  pages   = {339--343},
  year    = {1978},
  doi     = {10.1103/PhysRevLett.41.339}
}

@article{liechtenstein1987exchange,
  author  = {Liechtenstein, A. I. and Katsnelson, M. I. and Antropov, V. P. and Gubanov, V. A.},
  title   = {Local Spin Density Functional Approach to the Theory of Exchange Interactions in Ferromagnetic Metals and Alloys},
  journal = {Journal of Magnetism and Magnetic Materials},
  volume  = {67},
  number  = {1},
  pages   = {65--74},
  year    = {1987},
  doi     = {10.1016/0304-8853(87)90721-9}
}

@manual{vampiremanual2018,
  author       = {Evans, R. F. L. and Meilak, D. and Naden, A. and Biternas, A.},
  title        = {{VAMPIRE} User Manual, Software Version 7.0},
  organization = {Department of Physics, University of York},
  year         = {2025},
  url          = {https://vampire.york.ac.uk/resources/vampire-manual.pdf}
}

@article{fisher1972finite,
  author  = {Fisher, M. E. and Barber, M. N.},
  title   = {Scaling Theory for Finite-Size Effects in the Critical Region},
  journal = {Physical Review Letters},
  volume  = {28},
  number  = {23},
  pages   = {1516--1519},
  year    = {1972},
  doi     = {10.1103/PhysRevLett.28.1516}
}

@article{binder1981finite,
  author  = {Binder, K.},
  title   = {Finite Size Scaling Analysis of {Ising} Model Block Distribution Functions},
  journal = {Zeitschrift f{\"u}r Physik B Condensed Matter},
  volume  = {43},
  number  = {2},
  pages   = {119--140},
  year    = {1981},
  doi     = {10.1007/BF01293604}
}

@article{pajda2001exchange,
  author  = {Pajda, M. and Kudrnovsk{\'y}, J. and Turek, I. and Drchal, V. and Bruno, P.},
  title   = {Ab Initio Calculations of Exchange Interactions, Spin-Wave Stiffness Constants, and Curie Temperatures of {Fe}, {Co}, and {Ni}},
  journal = {Physical Review B},
  volume  = {64},
  pages   = {174402},
  year    = {2001},
  doi     = {10.1103/PhysRevB.64.174402}
}

@article{yu2008nickel,
  author  = {Yu, P. and Jin, X. F. and Kudrnovsk{\'y}, J. and Wang, D. S. and Bruno, P.},
  title   = {Curie Temperatures of {fcc} and {bcc} Nickel and Permalloy: Supercell and Green's Function Methods},
  journal = {Physical Review B},
  volume  = {77},
  number  = {5},
  pages   = {054431},
  year    = {2008},
  doi     = {10.1103/PhysRevB.77.054431}
}

@article{colvin1965fccco,
  author  = {Colvin, R. V. and Arajs, S.},
  title   = {Magnetic Susceptibility of Face-Centered Cubic Cobalt Just above the Ferromagnetic Curie Temperature},
  journal = {Journal of Physics and Chemistry of Solids},
  volume  = {26},
  number  = {2},
  pages   = {435--437},
  year    = {1965},
  doi     = {10.1016/0022-3697(65)90174-5}
}

@article{wohlfarth1949nico,
  author  = {Wohlfarth, E. P.},
  title   = {Magnetic Properties of Nickel-Cobalt and Related Alloys},
  journal = {The London, Edinburgh, and Dublin Philosophical Magazine and Journal of Science},
  volume  = {40},
  number  = {310},
  pages   = {1095--1111},
  year    = {1949},
  doi     = {10.1080/14786444908521747}
}

@article{ahern1958nicu,
  author  = {Ahern, S. A. and Martin, M. J. C. and Sucksmith, W.},
  title   = {The Spontaneous Magnetization of Nickel+Copper Alloys},
  journal = {Proceedings of the Royal Society of London. Series A},
  volume  = {248},
  number  = {1253},
  pages   = {145--152},
  year    = {1958},
  doi     = {10.1098/rspa.1958.0235}
}

@article{kudrnovsky2008nialloys,
  author  = {Kudrnovsk{\'y}, Josef and Drchal, V{\'a}clav and Bruno, Patrick},
  title   = {Magnetic Properties of {fcc} {Ni}-Based Transition Metal Alloys},
  journal = {Physical Review B},
  volume  = {77},
  number  = {22},
  pages   = {224422},
  year    = {2008},
  doi     = {10.1103/PhysRevB.77.224422}
}

@article{almind2021coniheating,
  author  = {Almind, Mads R. and Vinum, Morten G. and Wismann, Sebastian T. and Hansen, Mikkel F. and Vendelbo, S{\o}ren B. and Engb{\ae}k, Jakob S. and Mortensen, Peter M. and Chorkendorff, Ib and Frandsen, Cathrine},
  title   = {Optimized {CoNi} Nanoparticle Composition for Curie-Temperature-Controlled Induction-Heated Catalysis},
  journal = {ACS Applied Nano Materials},
  volume  = {4},
  number  = {11},
  pages   = {11537--11544},
  year    = {2021},
  doi     = {10.1021/acsanm.1c01941}
}

@article{cao2023spin,
  author  = {Cao, Ang and N{\o}rskov, Jens K.},
  title   = {Spin Effects in Chemisorption and Catalysis},
  journal = {ACS Catalysis},
  volume  = {13},
  number  = {6},
  pages   = {3456--3462},
  year    = {2023},
  doi     = {10.1021/acscatal.2c06319}
}

@article{mortensen2017hysteresis,
  author  = {Mortensen, Peter M{\o}lgaard and Engb{\ae}k, Jakob Soland and Vendelbo, S{\o}ren Bastholm and Hansen, Mikkel Fougt and {\O}stberg, Martin},
  title   = {Direct Hysteresis Heating of Catalytically Active {Ni--Co} Nanoparticles as Steam Reforming Catalyst},
  journal = {Industrial \& Engineering Chemistry Research},
  volume  = {56},
  number  = {47},
  pages   = {14006--14013},
  year    = {2017},
  doi     = {10.1021/acs.iecr.7b02331}
}

@article{vinum2018dualfunction,
  author  = {Vinum, Morten G. and Almind, Mads R. and Engb{\ae}k, Jakob S. and Vendelbo, S{\o}ren B. and Hansen, Mikkel F. and Frandsen, Cathrine and Bendix, Jesper and Mortensen, Peter M.},
  title   = {Dual-Function Cobalt--Nickel Nanoparticles Tailored for High-Temperature Induction-Heated Steam Methane Reforming},
  journal = {Angewandte Chemie International Edition},
  volume  = {57},
  number  = {33},
  pages   = {10569--10573},
  year    = {2018},
  doi     = {10.1002/anie.201804832}
}

@article{carrey2011hysteresis,
  author  = {Carrey, Julian and Mehdaoui, Badreddine and Respaud, Marc},
  title   = {Simple Models for Dynamic Hysteresis Loop Calculations of Magnetic Single-Domain Nanoparticles: Application to Magnetic Hyperthermia Optimization},
  journal = {Journal of Applied Physics},
  volume  = {109},
  number  = {8},
  pages   = {083921},
  year    = {2011},
  doi     = {10.1063/1.3551582}
}

@article{fernandezreixach2025nicu,
  author  = {Fernandez Reixach, Pol and Chino Mamani, Maria Soledad and Kantarelis, Efthymios},
  title   = {Effect of {Cu} Addition on the Selectivity of {Ni}-Based Catalysts for Methylcyclohexane Dehydrogenation},
  journal = {Topics in Catalysis},
  volume  = {68},
  pages   = {2478--2493},
  year    = {2025},
  doi     = {10.1007/s11244-025-02209-6}
}

@article{koskin2023nisn,
  author  = {Koskin, Anton P. and Stepanenko, Sergey A. and Alekseeva, M. V. and Bulavchenko, O. A. and Gerasimov, E. Y. and Lysikov, A. I. and Yakovlev, Vadim A.},
  title   = {The Origin of Extraordinary Selectivity in Dehydrogenation of Methylcyclohexane over {Ni--Sn}-Based Catalysts},
  journal = {Chemical Engineering Journal},
  volume  = {476},
  pages   = {146629},
  year    = {2023},
  doi     = {10.1016/j.cej.2023.146629}
}

@article{xu2022paramagnetic,
  author  = {Xu, Gaomou and Cai, Cheng and Wang, Tao},
  title   = {Toward Sabatier Optimal for Ammonia Synthesis with Paramagnetic Phase of Ferromagnetic Transition Metal Catalysts},
  journal = {Journal of the American Chemical Society},
  volume  = {144},
  number  = {50},
  pages   = {23089--23095},
  year    = {2022},
  doi     = {10.1021/jacs.2c10603}
}

@article{zhang2024spinpromotion,
  author  = {Zhang, Ke and Cao, Ang and Wandall, Lau Halkier and Vernieres, Jerome and Kibsgaard, Jakob and N{\o}rskov, Jens K. and Chorkendorff, Ib},
  title   = {Spin-Mediated Promotion of {Co} Catalysts for Ammonia Synthesis},
  journal = {Science},
  volume  = {383},
  number  = {6689},
  pages   = {1357--1363},
  year    = {2024},
  doi     = {10.1126/science.adn0558}
}

@article{xu2024demagnetizing,
  author  = {Xu, Gaomou and Sun, Licheng and Wang, Tao},
  title   = {Demagnetizing Ferromagnetic Catalysts to the Sabatier Optimal of Haber--Bosch Process},
  journal = {JACS Au},
  volume  = {4},
  number  = {4},
  pages   = {1405--1412},
  year    = {2024},
  doi     = {10.1021/jacsau.3c00785}
}

@article{xu2025magneticstatus,
  author = {Xu, Gaomou and Wang, Tao},
  title = {Determining the Magnetic Status of Active Sites on Nanocatalysts},
  journal = {The Journal of Physical Chemistry Letters},
  year = {2025},
  volume = {16},
  number = {6},
  pages = {1447--1452},
  doi = {10.1021/acs.jpclett.5c00020}
}

@article{jin2017thermophysical,
  author  = {Jin, K. and Mu, S. and An, K. and Porter, W. D. and Samolyuk, G. D. and Stocks, G. M. and Bei, H.},
  title   = {Thermophysical Properties of {Ni}-Containing Single-Phase Concentrated Solid Solution Alloys},
  journal = {Materials \& Design},
  volume  = {117},
  pages   = {185--192},
  year    = {2017},
  doi     = {10.1016/j.matdes.2016.12.079}
}

@inproceedings{leger1971curie,
  author    = {Leger, J. M. and Susse, C. and Vodar, B.},
  title     = {Experimental Determination of Curie Points of Ferromagnets up to 90 Kilobars---Possible Use for Calibration of High Pressure},
  booktitle = {Accurate Characterization of the High-Pressure Environment},
  editor    = {Lloyd, Edward C.},
  series    = {NBS Special Publication},
  number    = {326},
  pages     = {251--256},
  publisher = {National Bureau of Standards},
  address   = {Washington, DC},
  year      = {1971},
  url       = {https://nvlpubs.nist.gov/nistpubs/Legacy/SP/nbsspecialpublication326.pdf}
}

@article{bruno2003renormalized,
  author  = {Bruno, Patrick},
  title   = {Exchange Interaction Parameters and Adiabatic Spin-Wave Spectra of Ferromagnets: A {Renormalized Magnetic Force Theorem}},
  journal = {Physical Review Letters},
  volume  = {90},
  number  = {8},
  pages   = {087205},
  year    = {2003},
  doi     = {10.1103/PhysRevLett.90.087205}
}

@article{alshaikhali2015nonprecious,
  author  = {Al-ShaikhAli, Anaam H. and Jedidi, Abdesslem
             and Cavallo, Luigi and Takanabe, Kazuhiro},
  title   = {Non-precious bimetallic catalysts for selective
             dehydrogenation of an organic chemical hydride system},
  journal = {Chemical Communications},
  year    = {2015},
  volume  = {51},
  number  = {65},
  pages   = {12931--12934},
  doi     = {10.1039/C5CC04016G}
}

@article{gulyaeva2020nicu,
  author  = {Gulyaeva, Yuliya K. and Alekseeva, Maria V.
             and Ermakov, Dmitry Yu. and Bulavchenko, Olga A.
             and Zaikina, Olesya O. and Yakovlev, Vadim A.},
  title   = {High-Loaded Nickel Based Sol--Gel Catalysts
             for Methylcyclohexane Dehydrogenation},
  journal = {Catalysts},
  year    = {2020},
  volume  = {10},
  number  = {10},
  pages   = {1198},
  doi     = {10.3390/catal10101198}
}

@article{legendre2011nickel,
  author  = {Legendre, B. and Sghaier, M.},
  title   = {Curie Temperature of Nickel},
  journal = {Journal of Thermal Analysis and Calorimetry},
  year    = {2011},
  volume  = {105},
  number  = {1},
  pages   = {141--143},
  doi     = {10.1007/s10973-011-1448-2}
}

@article{broniewski1935nico,
  author  = {Broniewski, W. and Pietrek, W.},
  title   = {Sur la structure des alliages nickel-cobalt},
  journal = {Comptes Rendus Hebdomadaires des S{\'e}ances de l'Acad{\'e}mie des Sciences},
  year    = {1935},
  volume  = {201},
  pages   = {206--208}
}

@article{takahashi1996nicu,
  author  = {Takahashi, S. and Li, X. G. and Chiba, A.},
  title   = {The influence of plastic deformation on the magnetic properties of {Ni$_{50}$Cu$_{50}$} alloy},
  journal = {Journal of Physics: Condensed Matter},
  year    = {1996},
  volume  = {8},
  number  = {27},
  pages   = {5101--5105},
  doi     = {10.1088/0953-8984/8/27/018}
}

\end{document}